\documentclass[12pt]{article}

\usepackage{sbc-template}
\usepackage{graphicx,url}
\usepackage[utf8]{inputenc}
\usepackage[english]{babel}

\usepackage{booktabs}
\usepackage{nicematrix}
\usepackage{subcaption}
\usepackage{paralist}
\usepackage{numprint}
\usepackage{placeins}
\usepackage{amsmath,amssymb,amsthm}
\usepackage{dsfont}
\usepackage{xcolor}

\usepackage[colorlinks=true,allcolors=black,anchorcolor=red,backref=page]{hyperref}
\usepackage[noabbrev,nameinlink]{cleveref}

\title{A sociotechnical analysis of the influence of the Santos Dumont supercomputer on Brazilian scientific production and collaboration}

\author{Roger de Souza Passos\inst{1}\and Antônio Tadeu Azevedo Gomes\inst{1}}

\address{Laboratório Nacional de Computação Científica (LNCC)\\
    Petrópolis -- RJ -- Brazil
    \email{rspassos@posgrad.lncc.br, atagomes@lncc.br}
}

\begin{document} 

\maketitle

\begin{abstract}
    The Santos Dumont supercomputer (SDumont) is a strategic research infrastructure in Brazil.
    Despite its role in promoting cutting-edge research, there is still no quantitative assessment of its impact on the Brazilian scientific community.
    Public investments in large-scale research infrastructures such as SDumont demand credible evaluation methods to inform policymakers, funding agencies, and infrastructure managers.
    However, it is difficult to quantify their impact, particularly structuring effects, i.e., how such infrastructures reshape scientific collaboration networks.
    This study proposes a statistical inference framework for network data to examine how infrastructures such as SDumont influence collaboration patterns.
    We constructed a weighted co-authorship network from 877 SDumont publications and 4018 external publications from the same user cohort (2016-2022).
    We measured changes in structural indices (e.g., giant component size, diameter, edge frequency) after removing SDumont publications and compared the observed changes with a reference distribution generated by removing equivalent samples of external publications using a cross-classified stratification design.
    Empirical results show that SDumont publications exert a statistically significant integrative effect on the network: they expand the giant connected component, reduce network fragmentation, shorten collaboration paths, and increase edge frequency.
    Notably, SDumont publications disproportionately introduce weak ties that bridge otherwise disjoint research groups.
    By framing a facility like SDumont as a factor that influences the structure of scientific collaboration networks, this study quantifies an impact dimension beyond tracking output volume, supporting evidence-based public investment in research infrastructures and national research capacity.
    
    \textbf{Keywords ---} Social Network Analysis, Supercomputing, Socio-Technical Systems, Impact Assessment
\end{abstract}

\newpage
\section{Introduction}

    The Santos Dumont supercomputer (SDumont) stands as one of the most important high-performance computing (HPC) infrastructures in Latin America dedicated to science.
    Maintained by the Brazilian National Laboratory for Scientific Computing (LNCC), it enables cutting-edge research across a wide range of scientific domains.\footnote{\url{https://sdumont.lncc.br}}
    As a strategic public investment, SDumont aims to accelerate scientific discovery, strengthening the national research ecosystem.
    However, because the outcomes of large-scale research infrastructures such as SDumont are often indirect and long-term, evaluating their broader socio-economic impact remains a challenge for policymakers, funding agencies, and infrastructure managers.
    The OECD's Reference Framework~\cite{OECD2019} highlights this growing need for credible methodologies to justify public spending on these facilities.

    Among the various impact dimensions outlined by the OECD, \emph{structuring effects} are especially important to the objective of establishing an enabling facility to support science.
    Specifically, these effects refer to the influence of the research infrastructure on the creation of collaboration networks, institutional ties, and the building of scientific communities.
    Yet, as the OECD report acknowledges, these social impacts are difficult to quantify using conventional assessment tools, given that many outcomes are not directly produced by the facility itself but rather by its users.
    In the Brazilian context, despite SDumont's central role in the national scientific landscape, to the best of our knowledge there is still no quantitative evaluation of its influence on the collaboration patterns of its users.

    To address this gap, we propose to analyze the impact of SDumont through a sociotechnical perspective.
    According to~\cite{Smaldino2025}, an information architecture comprises the structural features and affordances that enable and constrain information flow and interactions within a population.
    As a public supercomputing facility, SDumont provides key computational affordances (e.g., enabling complex simulations and data analysis) that enable a fundamental reshaping of how scientific knowledge is generated and shared~\cite{Towns2014,Haodong2025,Bianchini2026}.
    This capability allows for reducing barriers to inter-institutional and interdisciplinary collaboration aimed at tackling complex problems, establishing new communication pathways, and reconfiguring the structure of scientific co-authorship networks.
    Thus, beyond providing computational capacity, the supercomputer functions as an important element of the information architecture shaping the collaboration patterns of its user community.
    Consequently, examining SDumont through this sociotechnical lens allows us to empirically observe how such infrastructures influence scientific interactions.

    Based on this sociotechnical perspective, this study aims to answer the following question:
    \emph{Do publications associated with the use of SDumont exhibit a distinct structuring effect on the co-authorship network of its users?}
    Accordingly, we pursue three main objectives:
    \begin{inparaenum}[(i)]
    \item we compile a database of publications authored by SDumont users from 2016 to 2022, including both those produced within the supercomputer context (so-called ``SDumont publications'') and those produced externally;
    \item we construct and characterize the co-authorship network derived from this database; and
    \item we compare the structural changes (in terms of connectivity, reachability, and collaboration intensity) in the co-authorship network when we remove SDumont publications with a reference distribution obtained by randomly removing equivalent samples of external publications from the co-authorship network through cross-classified stratification.
    \end{inparaenum}
    With this comparison, we aim to isolate the specific contribution of the infrastructure to the reconfiguration of scientific collaboration networks.

    Our main findings are that SDumont publications significantly change the co-authorship network, increasing its giant connected component, reducing its number of components, shortening its collaboration paths, and increasing its total edge frequency.
    These effects are significantly greater than those observed in the reference distribution, providing evidence of a distinct structuring role for SDumont publications on the collaboration network.
    In particular, SDumont publications contribute disproportionately to infrequent, weak ties connecting otherwise distinct clusters of recurrent collaborations.
    These ties are consistent with a role for SDumont in enabling broader or more cross-disciplinary collaboration.
    In a broader context, these findings highlight the sociotechnical role of a national supercomputing infrastructure in the influence of collaborative scientific ecosystems.
    Ultimately, quantifying these structuring effects provides evidence to inform public policies that promote technological sovereignty and scientific capacity.
     
    The remainder of this paper is organized as follows.
    \Cref{sec:related-work} reviews related studies on the scientific impact of supercomputers and similar research infrastructures.
    \Cref{sec:methodology} details the data collection and processing, network construction, and comparative impact assessment.
    \Cref{sec:results} presents and discusses the empirical findings.
    \Cref{sec:conclusion} summarizes the contributions, discusses limitations and offers directions for future work.
    

\section{Related Work}\label{sec:related-work}

The evaluation of public investment in cyberinfrastructures and HPC facilities has traditionally relied on financial and operational accounting frameworks~\cite{Stewart2019}.
For instance,~\cite{Stewart2023} evaluated the economic efficiency of the Extreme Science and Engineering Discovery Environment (XSEDE) by calculating a return on investment proxy, comparing the estimated market value of delivered computational and support services against operational costs.
While such accounting methods provide essential justification for funding agencies by quantifying cost-effectiveness,~\cite{OECD2019} notes that the impact of research infrastructures cannot always be assessed with an exclusive focus on scientific activities or financial return on investment.
This limitation emphasizes the need for complementary evaluation approaches capable of capturing the broader, non-monetary value that supercomputing centers generate within the scientific community.

To capture this non-financial impact, several studies relied on bibliometric methods to evaluate the scientific output of large-scale research infrastructures in general.
Within the context of HPC facilities, \cite{Wang2018} and~\cite{Laszewski2021} evaluated the scientific impact of XSEDE by employing normalized citation metrics, demonstrating that supercomputer-enabled research achieves higher citation rates and percentile rankings than discipline averages.
Other researchers have linked system execution logs directly to scientific outputs:~\cite{Knepper2016} used CPU-hour consumption on XSEDE to visualize relationships between resource allocation, publication volume, and scientific fields, while~\cite{Lee2017} applied a property graph to model the connections between job execution logs, project allocations, and user publications at the Titan supercomputer operated by Oak Ridge Leadership Computing Facility.
Outside the context of HPC facilities, \cite{Silva2019} evaluated a synchrotron radiation facility by combining co-authorship networks and normalized impact indicators, showing that while internal staff and outside user groups exhibit distinct collaboration structures, both achieve comparable scientific impact.

Although the studies above demonstrate, in various ways, how large-scale research infrastructures drive scientific output, they do not examine how the access to them actively reshapes the collaboration patterns within their user community.
To address this gap,~\cite{Shah2024} utilized social network analysis and agent-based modeling to evaluate the impact of a centralized supercomputer within a single academic institution.
By comparing cohorts of researchers with and without supercomputer accounts across annual co-authorship networks, they showed that the supercomputer users exhibit higher local node indices (namely degree and betweenness centrality, interpreted as collaborativeness and interdisciplinarity) and greater efficacy in propagating ideas.
In this sense, our work differs from~\cite{Shah2024} in two fundamental respects.
First, their study is bounded by a single university setting; SDumont operates as a nationwide public supercomputer serving a diverse research community across multiple institutions.
Second, while \cite{Shah2024} focus on individual level node characteristics by comparing users against non-users, we perform an intra-cohort comparison specifically among SDumont users, evaluating their facility-supported publications against their external output.
This design allows us to isolate whether supercomputer-enabled research exerts a distinct influence on the structural properties of the co-authorship network.

Most closely aligned with our comparative approach,~\cite{Li2025} investigated large-scale research facilities in China by contrasting facility-supported publications against non-facility publications authored by the same researchers.
Using a Monte Carlo simulation strategy to extract sample-matched sets of non-facility papers, they compared the structural properties of facility and non-facility collaboration networks, finding that facility research promotes denser, lower-modularity networks with a higher reliance on technical support personnel.
Despite these shared comparative goals, our work departs from~\cite{Li2025} in three methodological respects (see~\cref{sec:methodology}).
First, while they constructed their external reference dataset using all co-authors appearing in facility papers without isolating registered facility users, we implement a more targeted cohort selection procedure.
By explicitly identifying registered SDumont users, we restrict our external dataset strictly to the non-facility publications of this verified user cohort.
Second, whereas~\cite{Li2025} focus primarily on network density, modularity, and centrality Gini coefficients to model team organization and citation impact, we examine a broader set of global network indices analyzed jointly to evaluate connectivity, reachability, and collaboration intensity.
Third, regarding network evaluation, their study compares the structural indices of two standalone collaboration networks, constructed independently from facility and non-facility publications.
As structural indicators are inherently scale-dependent~\cite{Rodrigues2026}, direct comparisons between separate graphs can be misleading and should be addressed carefully.
In contrast, we construct a single, unified co-authorship network of the entire SDumont user community and evaluate the structural impact of SDumont publications by measuring network changes induced by their removal relative to a reference distribution of external publications.


\section{Methodology}\label{sec:methodology}

    In this paper we present an applied, quantitative, exploratory-descriptive, observational study. 
    Our methodology employs comparative social network analysis of secondary bibliographic data associated with a cohort of SDumont users.
    We describe the steps of our methodology in detail below.

    \subsection{Database construction}

        The empirical analysis relies on two complementary bibliometric datasets: an \emph{internal dataset} comprising publications reported as outcomes of SDumont usage, and an \emph{external dataset} capturing publications authored by the same cohort of users outside the supercomputer context.
        Both datasets are restricted to journal publications published between 2016 and 2022, a time window in which projects had been completed and therefore stable internal publication records were available.
        The construction pipeline integrates three primary data sources:
        \begin{inparaenum}[(i)]
        \item the SDumont internal registry, containing user profiles, project records, and self-reported publications;
        \item the Crossref REST API, providing standardized metadata for publications (e.g., publication date, title, DOI, author list metadata); and
        \item the ORCID public API, used to supplement author metadata with ORCID identifiers and to retrieve publicly listed works from researcher profiles.
        \end{inparaenum}
        
        \paragraph{Internal dataset.}
        The construction of the internal dataset involved a pipeline designed to enrich bibliographic metadata, resolve author identities and classify authors as SDumont users or external collaborators.
        The main steps of the processing pipeline of this dataset are as follows:
        \begin{enumerate}
            \item \emph{User consolidation:} we merged multiple entries in the SDumont user registry corresponding to the same researcher using heuristic matching on information such as name, affiliation, and email address.
            This step established a one-to-one mapping between SDumont user accounts and individual researchers, which will subsequently be linked as authors of the publications.
            \item \emph{Citation parsing:} we parsed the internal publication records, initially stored as unstructured citation strings, to extract structured fields.
            \item \emph{Metadata retrieval via Crossref:} we queried the Crossref API using the extracted titles and DOIs from each publication in order to retrieve standardized metadata, including detailed author lists with author names and ORCID identifiers, when available.
            \item \emph{Author ORCID supplementation:} we supplemented missing ORCID identifiers and validated existing ones by querying the ORCID API with the publication DOIs and author names, to enhance author disambiguation.
            \item \emph{Author-user linkage:} we matched authors against the consolidated user registry (step 1) using name similarity and the project under which the publication was reported.
            This step classifies each author as a specific SDumont user or an external collaborator.
        \end{enumerate}

        \paragraph{External dataset.}
        To capture publications of SDumont users outside the supercomputer context, we employed two combined approaches.
        For each user with an ORCID identifier in the internal dataset, we queried the Crossref API to retrieve all journal articles listing that ORCID.
        Concurrently, we extracted titles and DOIs of publicly listed works from each SDumont user's ORCID profile via the ORCID API, then fetched their full metadata through Crossref.
        We merged the two resulting sets, removed duplicates, and excluded publications already present in the internal dataset.
        Finally, we applied steps 4 and 5 from the processing pipeline of the internal dataset to supplement metadata and identify users, ensuring consistency between the two datasets.

        \paragraph{Database curation and scope.}
        Given the inherent ambiguities in bibliometric data, we complemented the automated pipelines with a series of manual curation and validation steps to ensure integrity of the final datasets.
        These steps involved refining the SDumont user consolidation heuristic based on identified inconsistencies, and manually validating ORCID assignments whenever the automated retrieval returned ambiguous or conflicting results.
        Furthermore, the author-user linkage required manual resolution in cases where automated matching was inconclusive, such as when multiple candidate users existed or when, regarding the internal dataset, a candidate did not align with the expected project context.
        These resolutions often fed back into refining the initial user consolidation.

        Ultimately, we implemented additional measures to further improve the comparability and reliability of the subsequent network analysis and maintain a consistent cohort of researchers across both datasets.
        For each ORCID-identified user, we calculated the proportion of their internal publications successfully retrieved via their ORCID.
        This proportion served as an approximation of the completeness of publications obtained using external APIs.
        Users with less than 50\% completeness were excluded from the final cohort and the publications from both datasets were filtered to include only those with at least one user meeting this completeness criterion.
        Lastly, to mitigate potential biases in network analysis introduced by publications with excessively long author lists, we retained only publications with at most 50 authors.
        The final internal dataset comprised 877 publications from 468 ORCID-identified users.
        The external dataset contained \numprint{4018} publications from the same users within the same time period, but that have not been reported as outcomes of SDumont usage.

    \subsection{Co-authorship network and structural indices}

        To investigate the collaboration patterns of SDumont users, we constructed a co-authorship network by integrating the internal and external datasets.
        The datasets were merged into a single comprehensive dataset comprising all publications associated with the cohort of SDumont users.
        Since both datasets already identified which authors are SDumont users (author-user linkage), we consolidated the non-user authors across the combined dataset.
        These authors were grouped into unique identities using ORCID identifiers when available, or a composite of exact name matching and co-authorship overlap with users.%
        \footnote{Automatic name disambiguation or identity consolidation can introduce two types of distortions:
        a single researcher appearing under multiple identities (synonym problem, which leads to node splitting) and a single identity encompassing more than one individual (homonym problem, which leads to node merging)~\cite{Gomide2021}.
        The strategy adopted in this study utilizes ORCID as a gold standard for disambiguation~\cite{Kim2021}, combined with a strict grouping heuristic.
        The latter approach prioritizes avoiding the homonym problem over the synonym problem (preferring potential node splitting over incorrect merging), as node merging distorts structural network properties more severely than node splitting~\cite{Kim2026}.}
        This consolidation step aims to ensure that, as is the case with previously identified users, an external collaborator appearing in more than one publication is represented by the same node in the network, reducing artificial splitting.

        Next, we will formally define the co-authorship network and its structural indices.
        Let $\mathcal{P}=\mathcal{P}_{int}\cup\mathcal{P}_{ext}$ be the set of all publications, where $\mathcal{P}_{int}$ contains the SDumont publications and $\mathcal{P}_{ext}$ contains the external publications from the same cohort of users.
        Let $\mathcal{L}_p$ be the set of author identifiers for a publication $p\in\mathcal{P}$, and let ${\mathcal{L}=\bigcup\limits_{p\in\mathcal{P}}\mathcal{L}_p}$ be the set of all unique author identifiers after the consolidation steps. 
        The cohort of SDumont users is denoted by $\mathcal{L}_c\subset\mathcal{L}$, comprising the 468 users with valid ORCID identifiers who passed the completeness filter.
        By construction, every publication has at least one author in $\mathcal{L}_c$. 

        The co-authorship network is an undirected weighted graph $G=(V,E)$, where each node $v \in V$ corresponds to a unique author identifier $l_v \in \mathcal{L}$.
        An edge $(u,v)\in E$ exists iff $l_u$ and $l_v$ co-authored at least one publication in $\mathcal{P}$. 
        Each edge has a weight 
        $$w(u,v)=\sum\limits_{p\in\mathcal{P}}\mathds{1}_{\{l_u,l_v\}\subseteq\mathcal{L}_p},$$ 
        \noindent representing the number of co-authored publications between the pair, where $\mathds{1}$ is the indicator function that evaluates to $1$ if $\{l_u,l_v\}\subseteq\mathcal{L}_p$ holds and $0$ otherwise.
        Intuitively, each publication $p$ induces a clique among its $|\mathcal{L}_p|$ authors, and the weight of an edge reflects the collaboration frequency between two authors.

        We computed a set of structural indices that reveal different aspects of connectivity, reachability, and collaboration intensity to characterize the collaboration patterns captured by the network.
        To define distance-based indices, let $d(u,v)$ denote the shortest path length, i.e., the minimum number of edges, between nodes $u$ and $v$.
        Similarly, let $d^w(u,v)$ define the weighted shortest path length between $u$ and $v$, where the cost of traversing an edge $(i,j)$ is given by $w(i,j)^{-1}$.
        As $d^w$ is measured by summing the inverse collaboration frequency, the paths involving frequent collaborations are considered shorter.
        For some of the indices, let also $G_{gcc} = (V_{gcc}, E_{gcc})$ denote the giant connected component (GCC) of $G$, defined as the largest connected subgraph in terms of the number of nodes.
        The network indices are defined as follows:
        \begin{itemize}
            \item \emph{Number of edges} ($|E|$): the total number of unique co-authorship links in $G$.
            \item \emph{Total frequency}: 
            $$W = \sum\limits_{(u,v)\in E}w(u,v),$$ 
            the total number of co-authorship instances in $G$, summing the weights of all edges.
            \item \emph{Average frequency}: 
            $$\bar{w} = \dfrac{W}{|E|},$$ 
            the average number of collaborations per link in $G$, indicating the typical recurrence of collaboration in the studied period (2016-2022).
            \item \emph{Size of the GCC} ($|V_{gcc}|$): the number of authors in the largest connected component, reflecting how many researchers are reachable directly or indirectly through co-authorship paths in the main collaborative cluster.
            \item \emph{Number of isolated nodes} ($N_0$): the count of nodes in $G$ with zero degree, i.e., authors who have no collaborations within the network.
            \item \emph{Number of non-trivial components} ($N^{>1}_C$): the number of connected components with at least two nodes.
            If $N^{>1}_C > 1$, there are smaller collaborative groups that are not connected to the main component.
            \item \emph{Diameter}: 
            $$d_{max} = \max_{u,v\in V_{gcc}}d(u,v),$$ 
            the longest shortest path length between any two nodes in $G_{gcc}$.
            \item \emph{Weighted diameter}: 
            $$d^w_{max} = \max_{u,v\in V_{gcc}}d^w(u,v),$$
            the maximum weighted shortest path length required to connect two researchers in $G_{gcc}$, where paths involving frequent collaborations are favored.
            \item \emph{Mean distance}:
            $$\bar{d} = \dfrac{1}{|V_{gcc}|(|V_{gcc}|-1)}\sum\limits_{\substack{u,v\in V_{gcc} \\ u\neq v}}d(u,v),$$
            the average shortest path length over all ordered pairs of nodes in $G_{gcc}$, indicating the average number of edges needed to connect two researchers in the main component.
            \item \emph{Mean weighted distance}:
            $$\bar{d^w} = \dfrac{1}{|V_{gcc}|(|V_{gcc}|-1)}\sum\limits_{\substack{u,v\in V_{gcc} \\ u\neq v}}d^w(u,v),$$
            the average weighted shortest path length over all ordered pairs in $G_{gcc}$, measuring how compact the scientific community captured by the GCC is when frequent interactions are considered to shorten paths.
        \end{itemize}

    \subsection{Impact assessment}

        Our main goal is to determine whether the characteristics of the co-authorship network are significantly shaped by the presence of SDumont publications, or---our \textit{null} hypothesis---whether the observed differences could arise from any arbitrary set of equivalent publications.
        Therefore, we conducted a comparative impact assessment to isolate the effect of the SDumont publications on the collaboration patterns of its users.
        To assess whether the observed differences in network structure are due to the SDumont context, we employed a reference model approach, a technique for testing hypotheses in social network analysis~\cite{Hobson2021}.
        Similar strategies based on Monte Carlo simulations have been used to compare characteristics of collaboration networks associated with large-scale research infrastructures~\cite{Li2025}.
        
        First, we constructed a reduced network $G' = (V, E')$ by removing the SDumont publications from the combined dataset (i.e., using $\mathcal{P} \setminus \mathcal{P}_{int}$).
        Note that the node set $V$ is identical to that of the full network, and only the edges and their weights are affected by the removal, potentially resulting in some nodes becoming isolated.
        The reduced network thus contains only collaborations established without explicit involvement of the SDumont supercomputer.
        For each structural index $I$ defined in the previous subsection, we computed the observed difference between the full and the reduced networks:
        $$\Delta I_{int} = I_G - I_{G'}$$
        A positive $\Delta I_{int}$ indicates that the presence of SDumont publications increases the value of the index in the full network, while a negative value indicates a decrease.
        
        One could argue that removing any set of $|\mathcal{P}_{int}| = 877$ publications from the full network would inevitably alter its structural properties, regardless of the context of those publications.
        To test the null hypothesis that the observed differences are simply an artefact of sample size and not specifically associated to the SDumont context, we employed the reference model approach by generating a reference distribution for each index $I$.
        The reference distribution is built by repeatedly sampling 877 publications without replacement from the external dataset ($\mathcal{P}_{ext}$), matching the size of the internal dataset.
        
        We employed a cross-classified stratification design~\cite{Cochran1977,Fienberg2007} to sample external publications that match key attributes of the SDumont publications.
        The strata were defined based on the joint distribution of three publication attributes: number of authors, number of cohort users (i.e., SDumont users among the authors), and publication year.
        The bins for these attributes were derived from the empirical distribution of the internal dataset.
        Given the potential sparsity of some strata (i.e., combinations of bins with very few or no external publications), we implemented a nearest-neighbor borrowing strategy: for each stratum with insufficient external publications, we drew publications from the closest available strata, ensuring that the total sample size was always achieved.
        Since all three attributes are ordinal, proximity was computed using the Manhattan distance on the ordinal bin indices.
        This strategy resembles donor selection in hot deck methods~\cite{Andridge2010}, although it is used here to complete the comparison sample.
        
        The procedure above aims to preserve the total number of collaborations, user involvement and temporal characteristics of the internal dataset, isolating the context (SDumont publications vs.\ external publications) as the primary variable of interest.
        For each sample $S_{ext} \subset \mathcal{P}_{ext}$ obtained, we constructed a network $G''$ by removing the sampled publications from the combined dataset (i.e., using $\mathcal{P}\setminus S_{ext}$) and calculated $\Delta I_{ext} = I_G - I_{G''}$.
        This was repeated \numprint{9999} times, and the observed $\Delta I_{int}$ was included in the reference distribution,\footnote{The reason for this inclusion is that if the null hypothesis is true, then the test statistics of the \numprint{9999} replicates and the test statistic of the observed data are all realizations of the same random variable, as described in~\cite{NORTH2002439}.} resulting in a total of \numprint{10000} values for each index.
        Finally, we compared $\Delta I_{int}$ against the 95\% confidence interval of the reference distribution (i.e., the 2.5 and 97.5\% quantiles).
        If the observed value falls outside this interval, we reject the null hypothesis, concluding that the impact of SDumont publications on that index is statistically significant and unlikely to have occurred by chance.
        
\section{Results and Discussion}\label{sec:results}

\begin{figure}[h!]
        \centering
        \includegraphics[width=\linewidth]{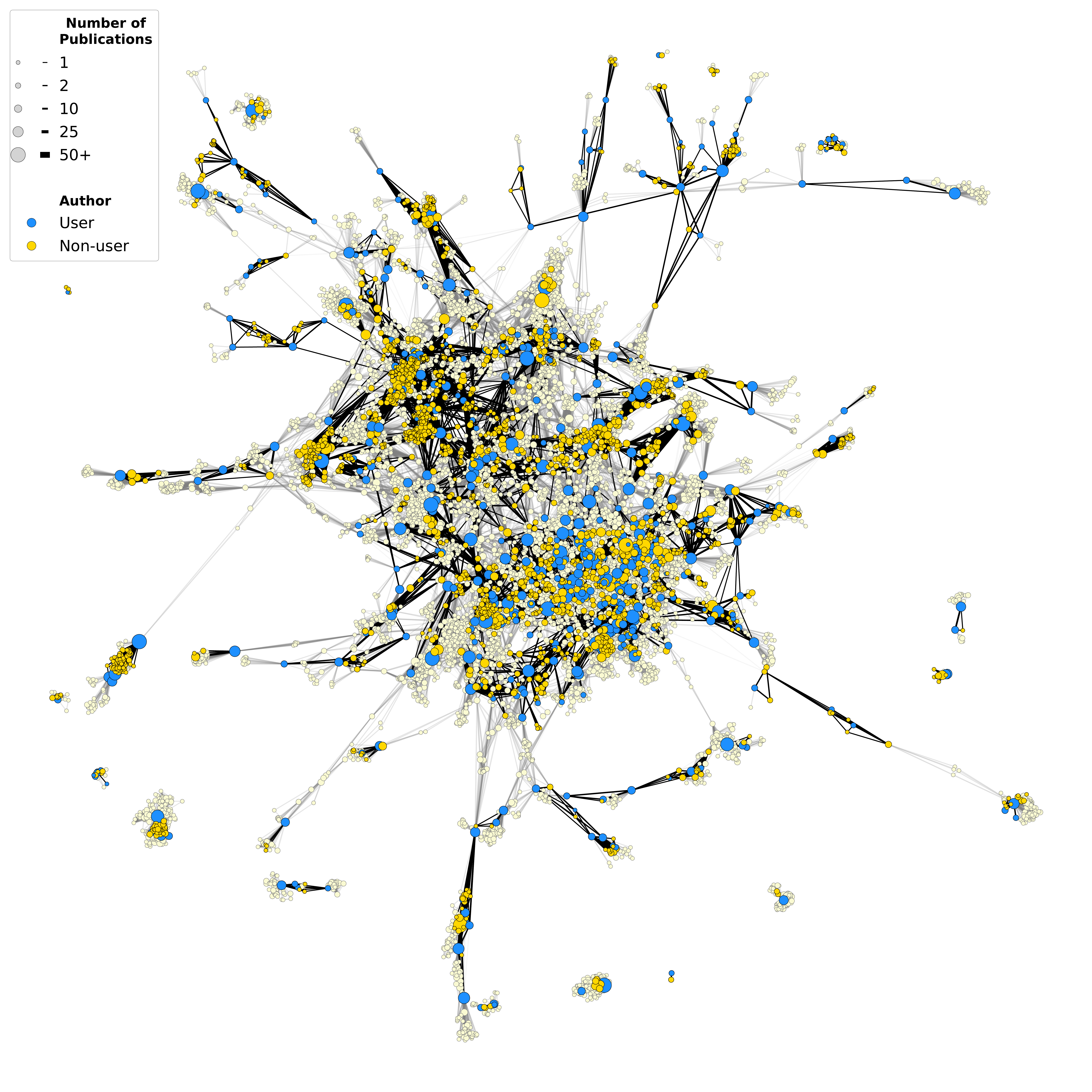}
        \caption{Co-authorship network of the considered cohort of SDumont users (blue) and their external collaborators (yellow).
        Node size and edge thickness are proportional to the number of publications.
        Nodes and edges associated with SDumont publications are highlighted, while those exclusively from the external dataset are faded.
        \label{fig:network-visualization}}
    \end{figure}

    This section presents the results of our comparative analysis and examines its implications.
    For reproducibility, the anonymized dataset and the analysis code are available at \url{https://doi.org/10.5281/zenodo.24953741}.
    \Cref{fig:network-visualization} then provides an overview of the co-authorship network of the cohort of SDumont users, highlighting the subnetwork derived from SDumont publications, which serves as the central subject of our analysis.
    
    \FloatBarrier

\subsection{Strata Analysis}

\begin{figure}[h!]
        \centering
        \includegraphics[width=\linewidth]{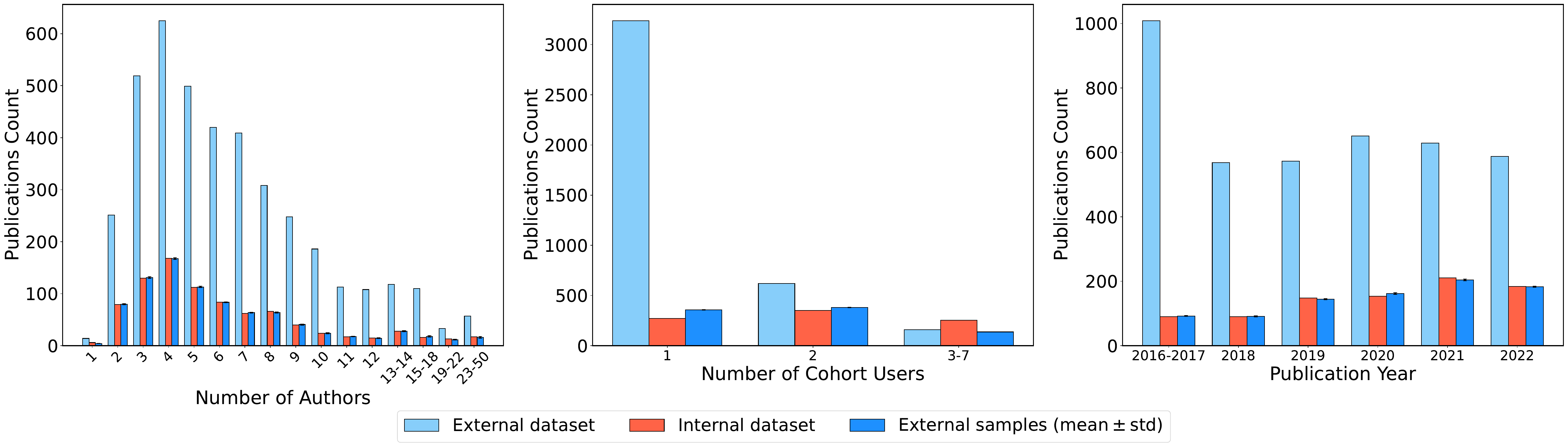}
        \caption{Distribution of publications across the stratification bins for the internal ($\mathcal{P}_{int}$) and external datasets ($\mathcal{P}_{ext}$), along with the mean and standard deviation of the counts in the sampled external publications.
        Each subplot corresponds to one of the attributes used in the sampling procedure.
        \label{fig:sampling}}
    \end{figure}

    \Cref{fig:sampling} verifies the sampling procedure by comparing the marginal distributions of the three stratification attributes across the internal, external, and sampled external datasets.
    Regarding the number of authors (left panel in~\cref{fig:sampling}), the internal and external datasets exhibit broadly similar distributions, with both peaking at four authors per publication.
    On average, the samples of external publications also closely follow the internal distribution across all bins.
    This similarity is very important, as the number of authors directly determines the number of co-authorship instances added to the network.
    In contrast, the number of cohort users per publication (central panel in~\cref{fig:sampling}) reveals a marked contextual difference:
    the external dataset is largely composed of publications with a single SDumont user, whereas the internal dataset shows a more balanced distribution, with a substantial share involving two or more users.
    Without the inclusion of this attribute in the stratification, random external samples would drastically underestimate the collective user involvement in SDumont publications.
    The sampling effectively mitigates this imbalance, but because external publications with 3-7 users are scarce, the nearest-neighbor borrowing strategy increases the means for 1-user and 2-user bins.
    Finally, temporal patterns (right panel in~\cref{fig:sampling}) also differ between contexts:
    internal publications are fewer in the early stages of SDumont operation (2016-2018), whereas external publications are more evenly distributed across the 2016-2022 window.
    The means of the external samples align closely with the counts of the internal dataset, controlling for potential temporal shifts in collaboration arrangements.
    Overall, we expect this match between the external samples and the internal dataset to mitigate confounding factors (see~\cref{sec:threats}), thereby strengthening the inference that the observed structural changes are specifically associated with the collaborative context of SDumont publications.
    
    \FloatBarrier

    \subsection{Impact Assessment}

    \Cref{tab:network_indices} summarizes the results.
    The full network $G$ comprises $\numprint{15587}$ authors connected by $\numprint{115049}$ unique co-authorship links, with an average frequency of $\approx1.31$, indicating that most edges represent a one-off collaboration.
    Over 91\% of the nodes are in the GCC, leaving the remaining authors scattered across 16 smaller non-trivial components.
    Despite this scale, the GCC exhibits relatively short paths: the mean distance is approximately 6 edges, or 4 when edge weights are considered.
    Removing SDumont publications (network $G'$) considerably alters this structure:
    the average frequency decreases, the GCC shrinks, the network fragments from 17 to 55 non-trivial components, and $\numprint{1749}$ authors become isolated.
    Consequently, all distance-based indices increase, indicating longer paths between researchers.
    However, to determine whether these differences are significant rather than mere artefacts of removing a fixed number of publications, we compare the observed differences ($\Delta I_{int}$) against the 95\% confidence intervals from the reference distributions, as detailed below.
    
    \begin{table}[h!]
        \centering
        \setlength{\tabcolsep}{.2cm}
        \renewcommand{\arraystretch}{1.25}
        \small
        \begin{NiceTabular}{lcccc}
            \CodeBefore
            \rowcolors{2}{}{gray!15}
            \Body
            \toprule
            \textbf{Network Index ($I$)} & $I_G$ & $I_{G'}$ & $\Delta I_{int}$ & 95\% CI \\
            \midrule
            Number of nodes ($|V|$) & $15587$ & $15587$ & $0$ & --- \\
            Number of edges ($|E|$) & $115049$ & $98276$ & $16773$ & $[16832, 18610]$ \\
            Total frequency ($W$) & $150569$ & $124466$ & $26103$ & $[24961, 27130]$ \\
            Average frequency ($\bar{w}$) & $1.30874$ & $1.26649$ & $0.04224$ & $[0.02063, 0.03895]$ \\
            Size of the GCC ($|V_{gcc}|$) & $14269$ & $11875$ & $2394$ & $[1589, 2059]$ \\
            Isolated nodes ($N_0$) & $0$ & $1749$ & $-1749$ & $[-1793, -1637]$ \\
            Non-trivial components ($N^{>1}_C$) & $17$ & $55$ & $-38$ & $[-7, -1]$ \\
            Diameter ($d_{max}$) & $16$ & $21$ & $-5$ & $[-2, 1]$ \\
            Weighted diameter ($d^w_{max}$) & $11.37619$ & $16.75460$ & $-5.37841$ & $[-3.47077, -0.82381]$ \\
            Mean distance ($\bar{d}$) & $6.01677$ & $6.69192$ & $-0.67515$ & $[-0.52897, -0.31299]$ \\
            Mean weighted distance ($\bar{d^w}$) & $4.02281$ & $4.69330$ & $-0.67049$ & $[-0.75256, -0.55574]$ \\
            \bottomrule
        \end{NiceTabular}

        \caption{Indices of the full network ($G$) and the reduced network ($G'$) after removing SDumont publications.
        $\Delta I_{int}$ represents the observed difference between the two networks.
        The 95\% confidence interval (95\% CI) was obtained from the reference distribution generated by 9,999 Monte Carlo simulations.
        \label{tab:network_indices}}
    \end{table}

\begin{figure}[h!]
        \centering
        \setkeys{Gin}{width=\linewidth}
        \begin{subfigure}{0.32\textwidth}
            \caption{\label{fig:hist-num-edges}}
            \includegraphics{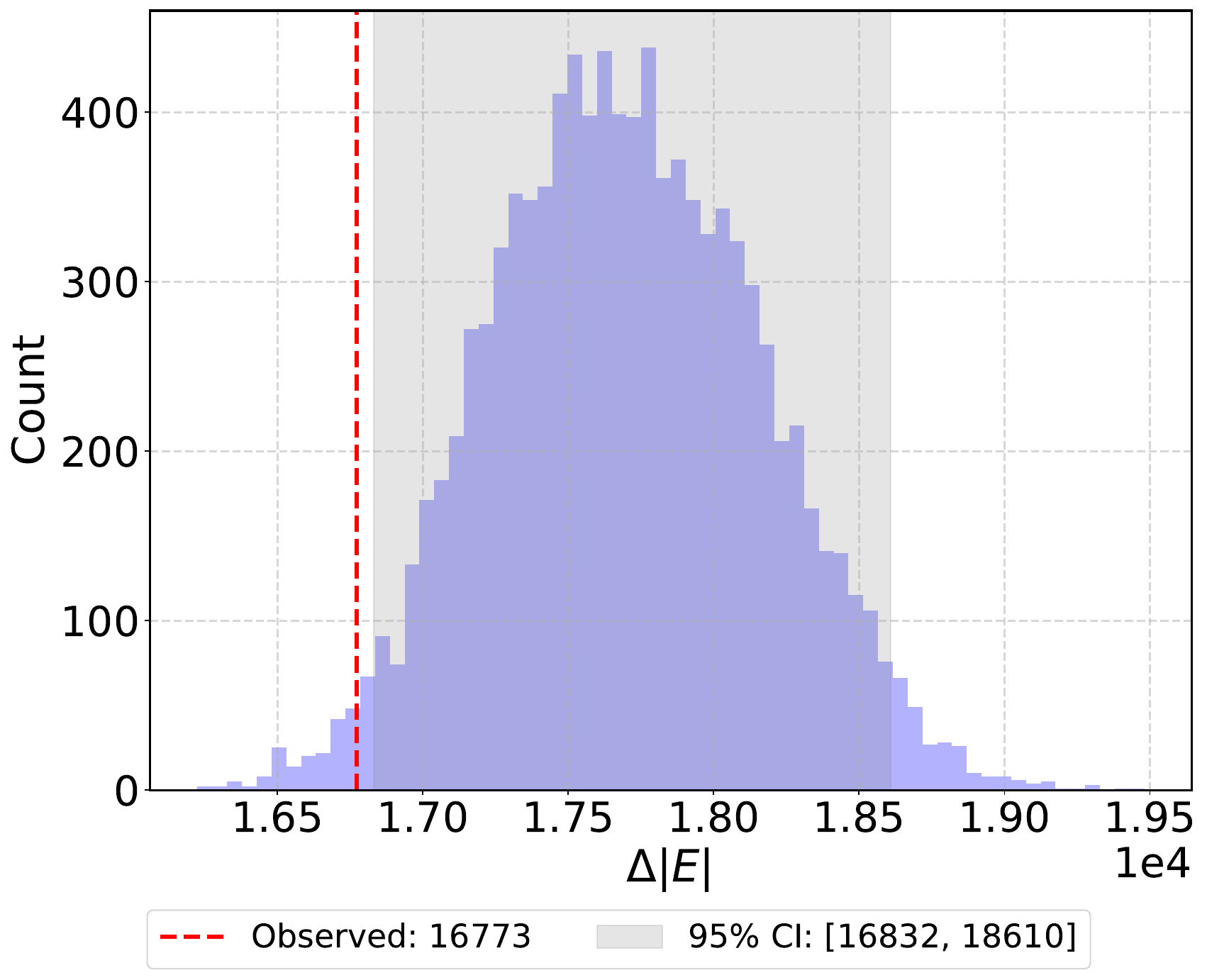}
        \end{subfigure}
        \hfil
        \begin{subfigure}{0.32\textwidth}
            \caption{\label{fig:hist-total-freq}}
            \includegraphics{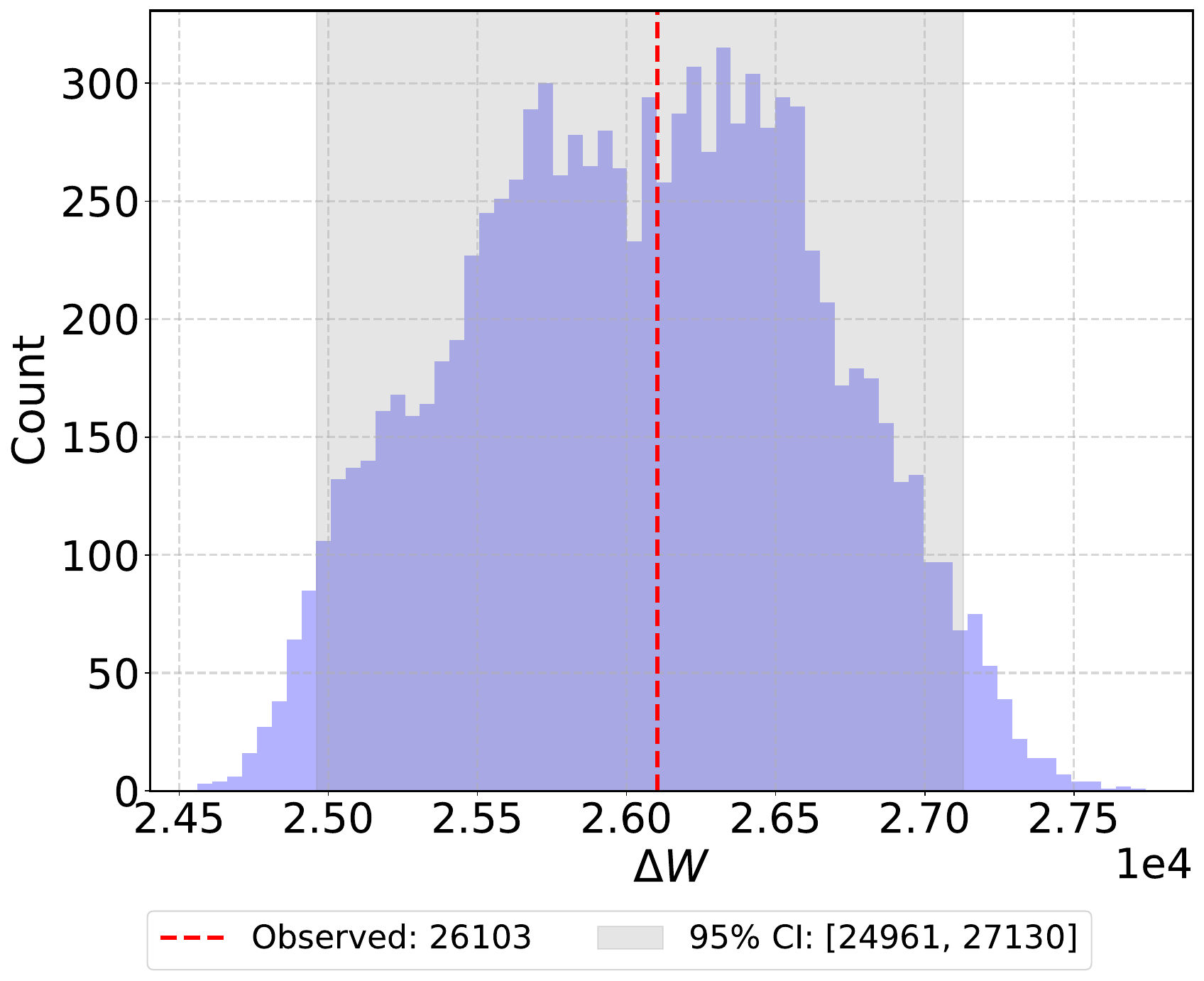}
        \end{subfigure}
        \hfil
        \begin{subfigure}{0.32\textwidth}
            \caption{\label{fig:hist-avg-freq}}
            \includegraphics{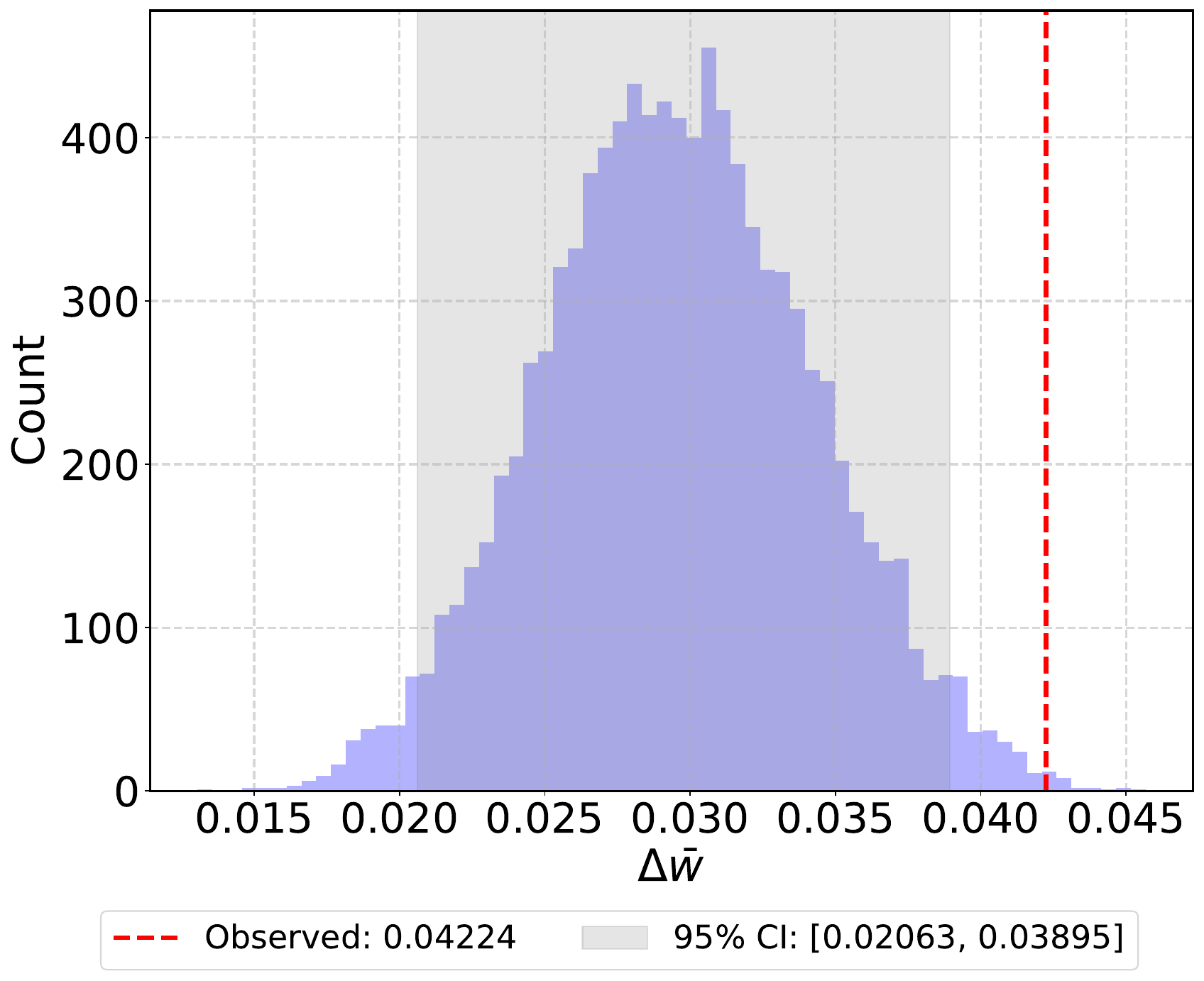}
        \end{subfigure}
        \caption{Reference distributions of the difference $\Delta I$ for the number of edges, total frequency, and average frequency. The vertical line marks the observed $\Delta I_{int}$ and the shaded area represents the 95\% confidence interval.\label{fig:results_1}}
    \end{figure}

    \Cref{fig:results_1} presents the reference distributions for the number of edges, total frequency, and average frequency.
    For the number of edges~(\cref{fig:hist-num-edges}), the observed difference falls below the 2.5\% quantile of the reference distribution, indicating that SDumont publications add significantly fewer unique edges than an equivalent random set of external publications.
    The total frequency~(\cref{fig:hist-total-freq}), conversely, shows no significant deviation from the reference distribution.
    This is an expected consequence of the stratification by number of authors, which preserves the total number of co-authorship instances added to the network.
    Lastly, the average frequency~(\cref{fig:hist-avg-freq}) exhibits a significant positive deviation, lying above the 97.5\% quantile.
    Taken together, these results suggest that SDumont publications are characterized by a higher level of repeated collaboration, while external publications tend to connect more non-overlapping author groups.

\begin{figure}[h!]
        \centering
        \setkeys{Gin}{width=\linewidth}
        \begin{subfigure}{0.32\textwidth}
            \caption{\label{fig:hist-gcc-size}}
            \includegraphics{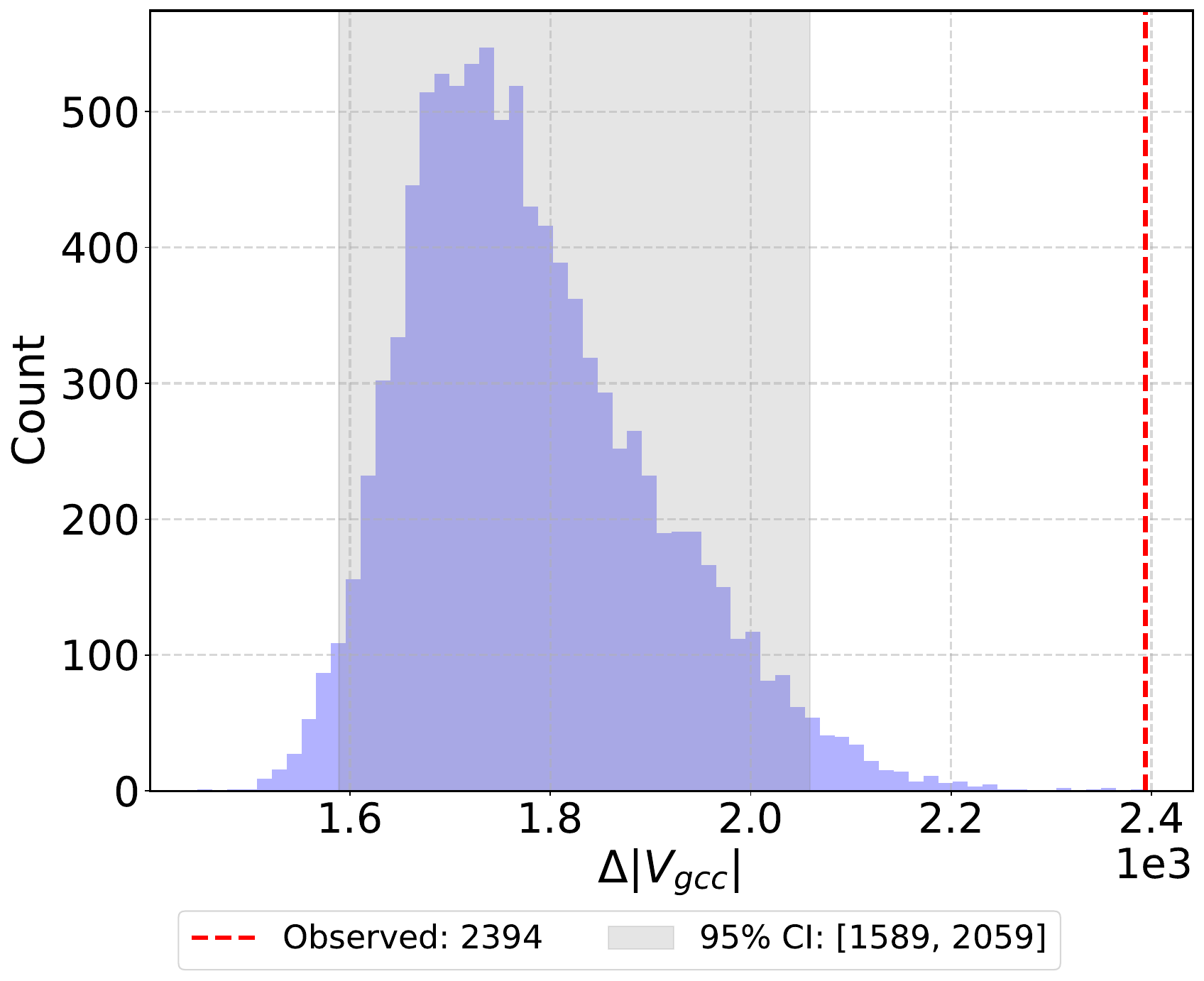}
        \end{subfigure}
        \hfil
        \begin{subfigure}{0.32\textwidth}
            \caption{\label{fig:hist-isolated-nodes}}
            \includegraphics{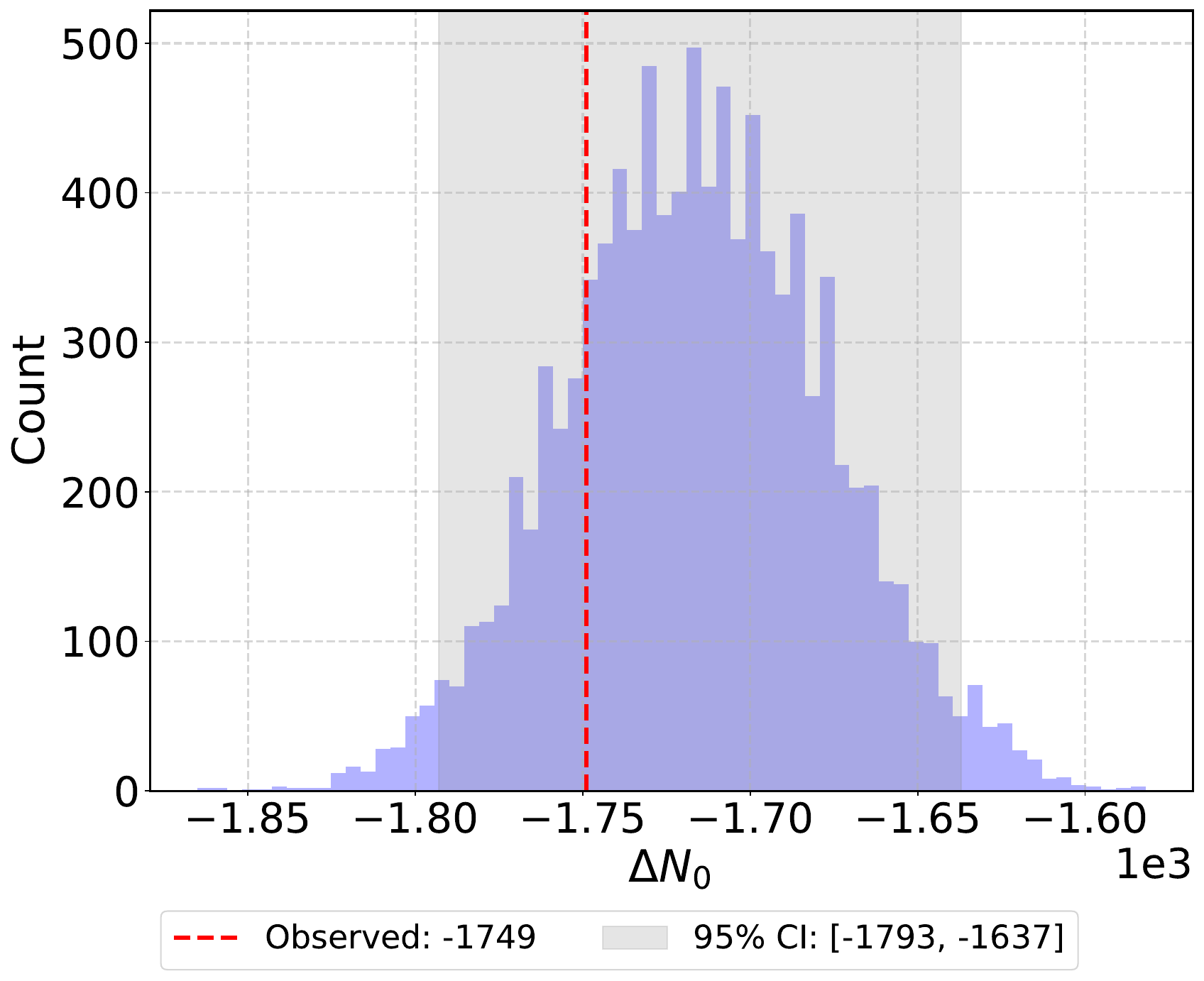}
        \end{subfigure}
        \hfil
        \begin{subfigure}{0.32\textwidth}
            \caption{\label{fig:hist-non-trivial-comps}}
            \includegraphics{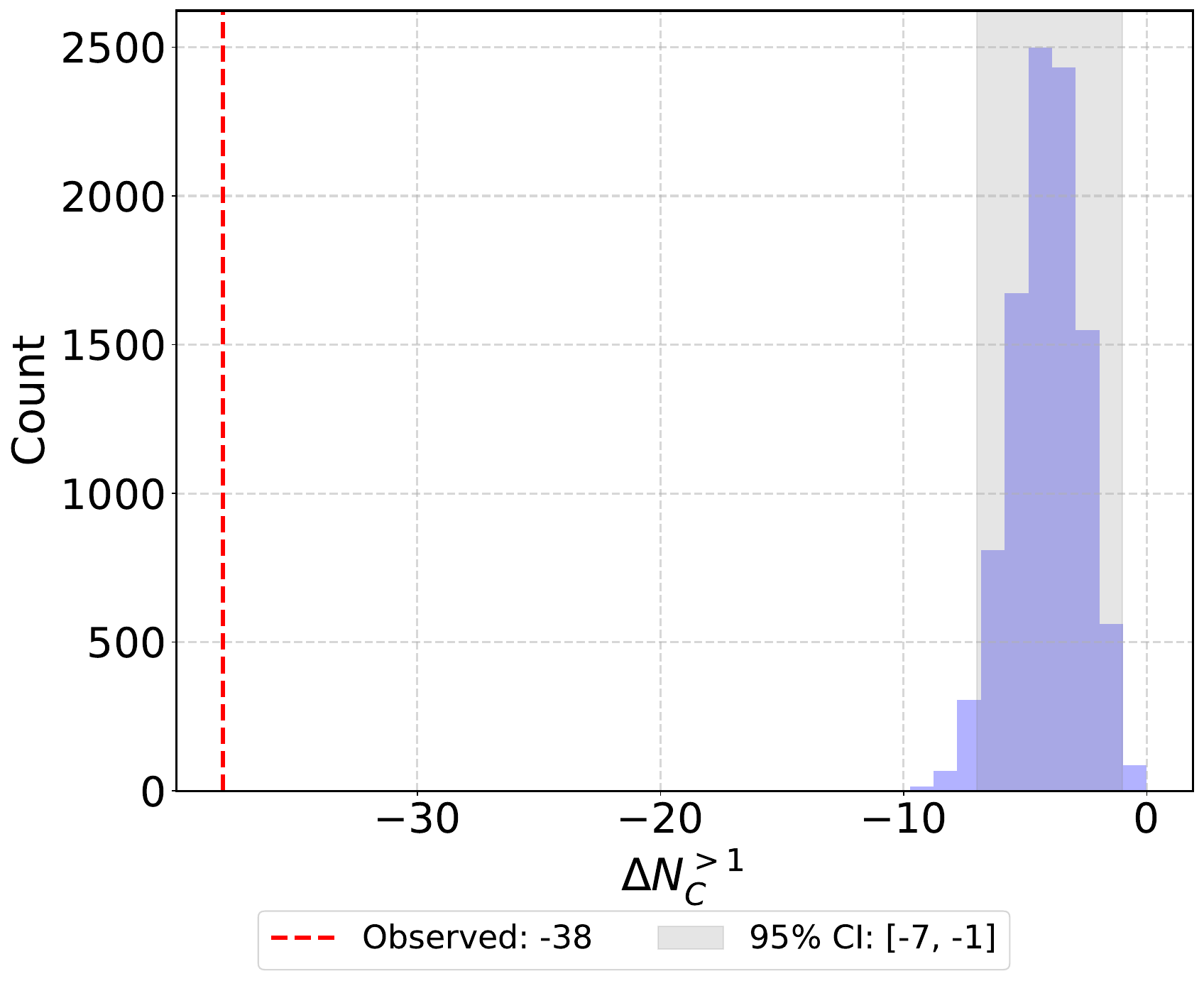}
        \end{subfigure}
        \caption{Reference distributions of the difference $\Delta I$ for the size of the GCC, number of isolated nodes, and number of non-trivial components. The vertical line marks the observed $\Delta I_{int}$ and the shaded area represents the 95\% confidence interval.
        \label{fig:results_2}}
    \end{figure}

    We now examine how SDumont publications shape global network connectivity.
    \Cref{fig:results_2} shows the reference distributions for the size of the GCC, the number of isolated nodes, and the number of non-trivial components.
    For the size of the GCC~(\cref{fig:hist-gcc-size}), the observed difference falls well above the 97.5\% quantile of the reference distribution, indicating that SDumont publications are significantly more effective at maintaining connectivity within the main collaborative cluster than an equivalent random set of external publications.
    Specifically, they are responsible for keeping \numprint{2394} authors connected to the GCC, a number far exceeding the expected range.
    The number of isolated nodes (\cref{fig:hist-isolated-nodes}), however, shows no significant deviation:
    the \numprint{1749} new authors attracted by SDumont publications are statistically indistinguishable from what an equivalent random set of publications would produce.
    This provides no evidence that the larger GCC arises from a greater influx of new authors.
    Instead, the number of non-trivial components~(\cref{fig:hist-non-trivial-comps}) indicates the underlying mechanism: the observed difference falls below the 2.5\% quantile, with a reduction of 38 components that is substantially larger than expected.
    Combined with the significantly lower number of unique edges added (\cref{fig:hist-num-edges}), these results suggest that SDumont publications play a integrative role by efficiently bridging otherwise disconnected components.
    
\begin{figure}[h!]
        \centering
        \setkeys{Gin}{width=\linewidth}
        \begin{subfigure}{0.33\textwidth}
            \caption{\label{fig:hist-diam}}
            \includegraphics{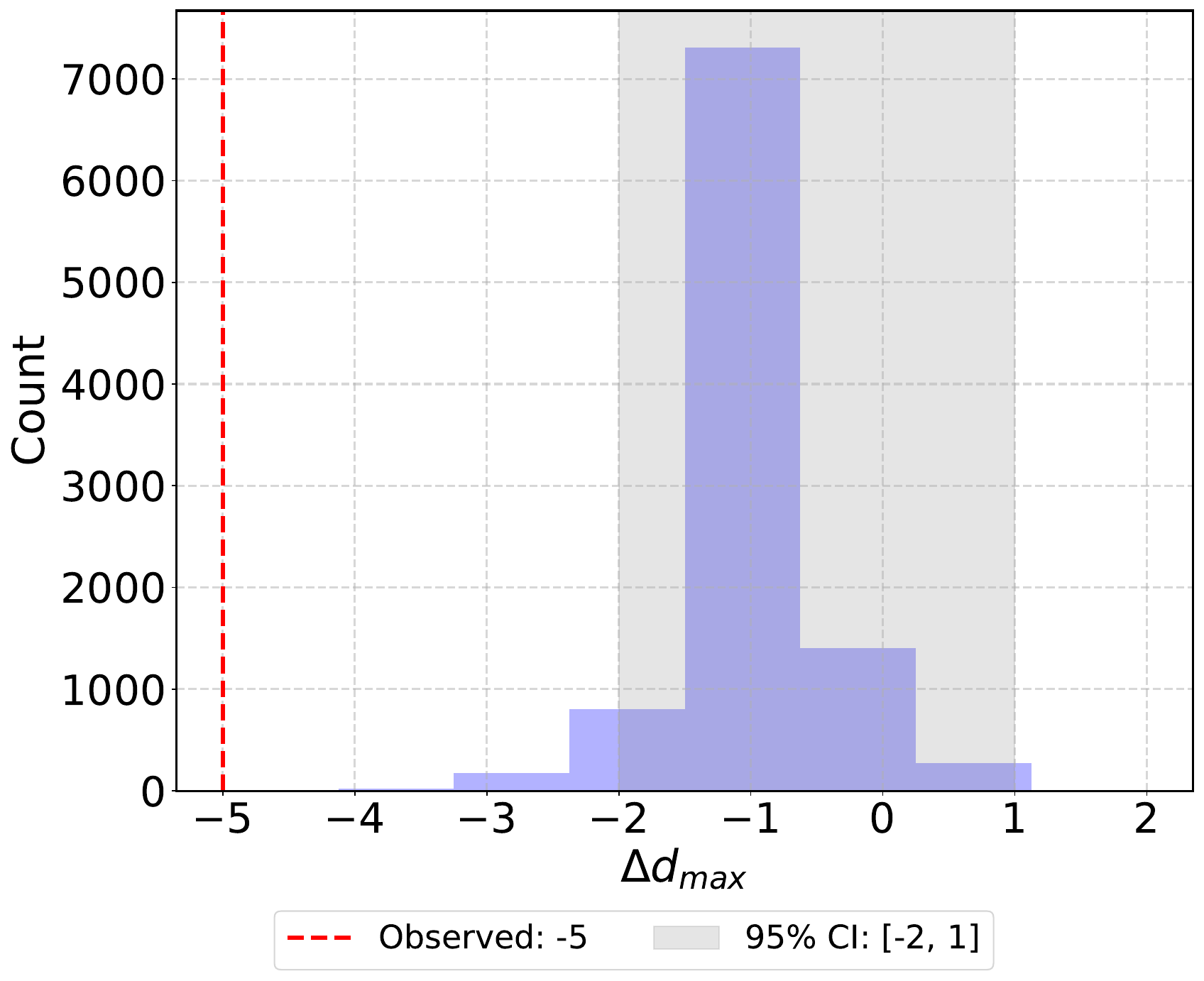}
        \end{subfigure}
        \hfil
        \begin{subfigure}{0.33\textwidth}
            \caption{\label{fig:hist-weighted-diam}}
            \includegraphics{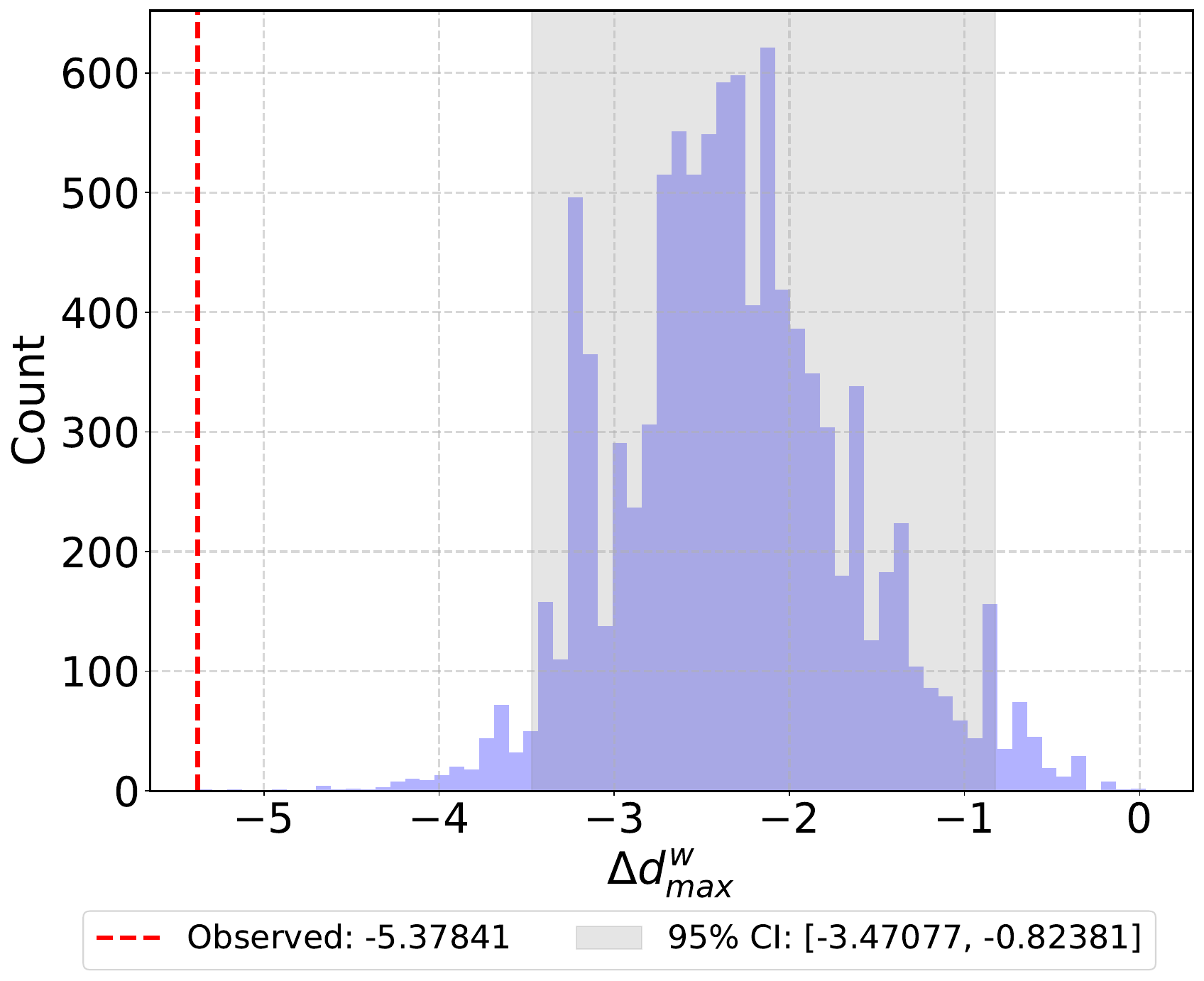}
        \end{subfigure}
        \hfil
        \begin{subfigure}{0.33\textwidth}
            \caption{\label{fig:hist-avg-dist}}
            \includegraphics{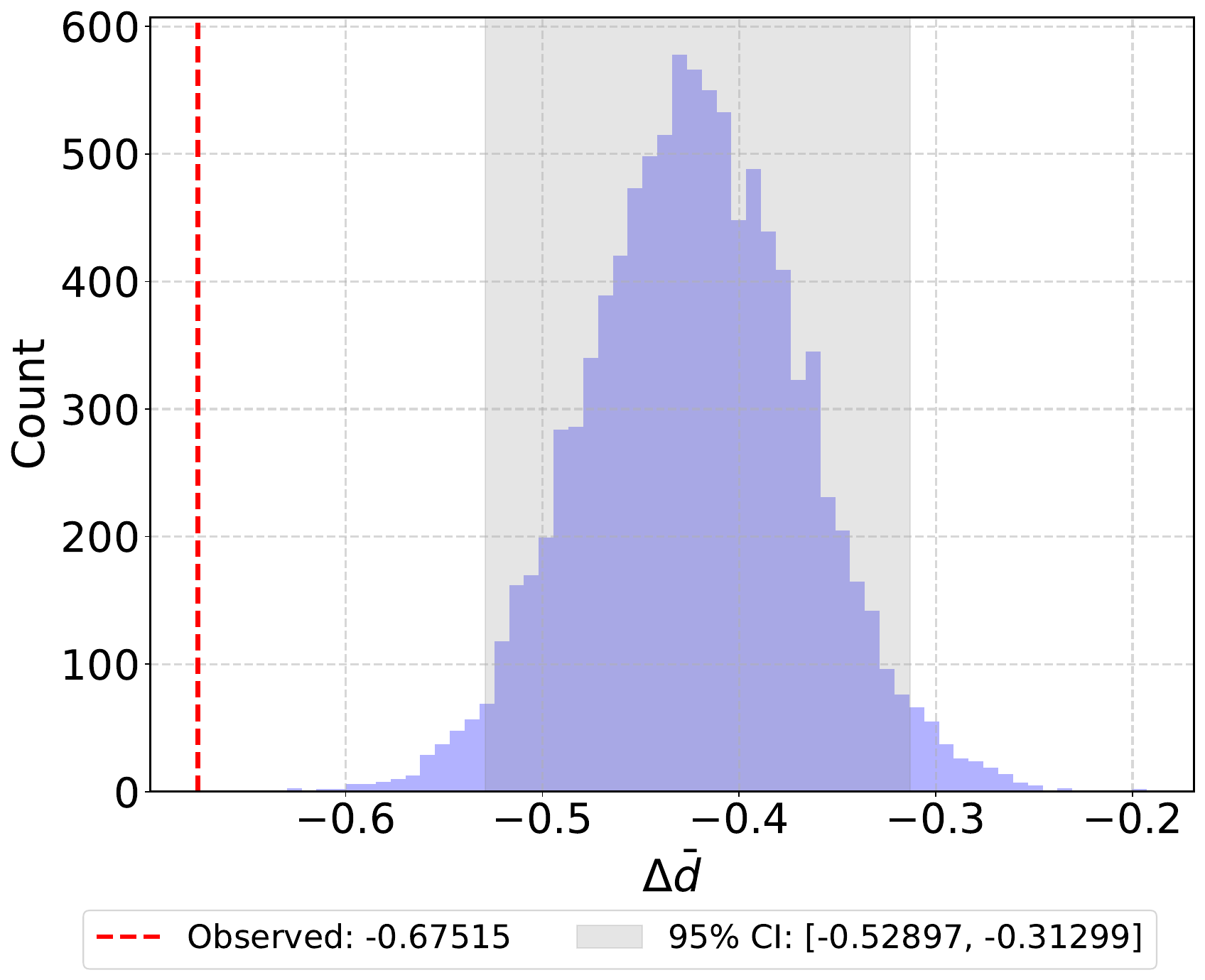}
        \end{subfigure}
        \hfil
        \begin{subfigure}{0.33\textwidth}
            \caption{\label{fig:hist-avg-weighted-dist}}
            \includegraphics{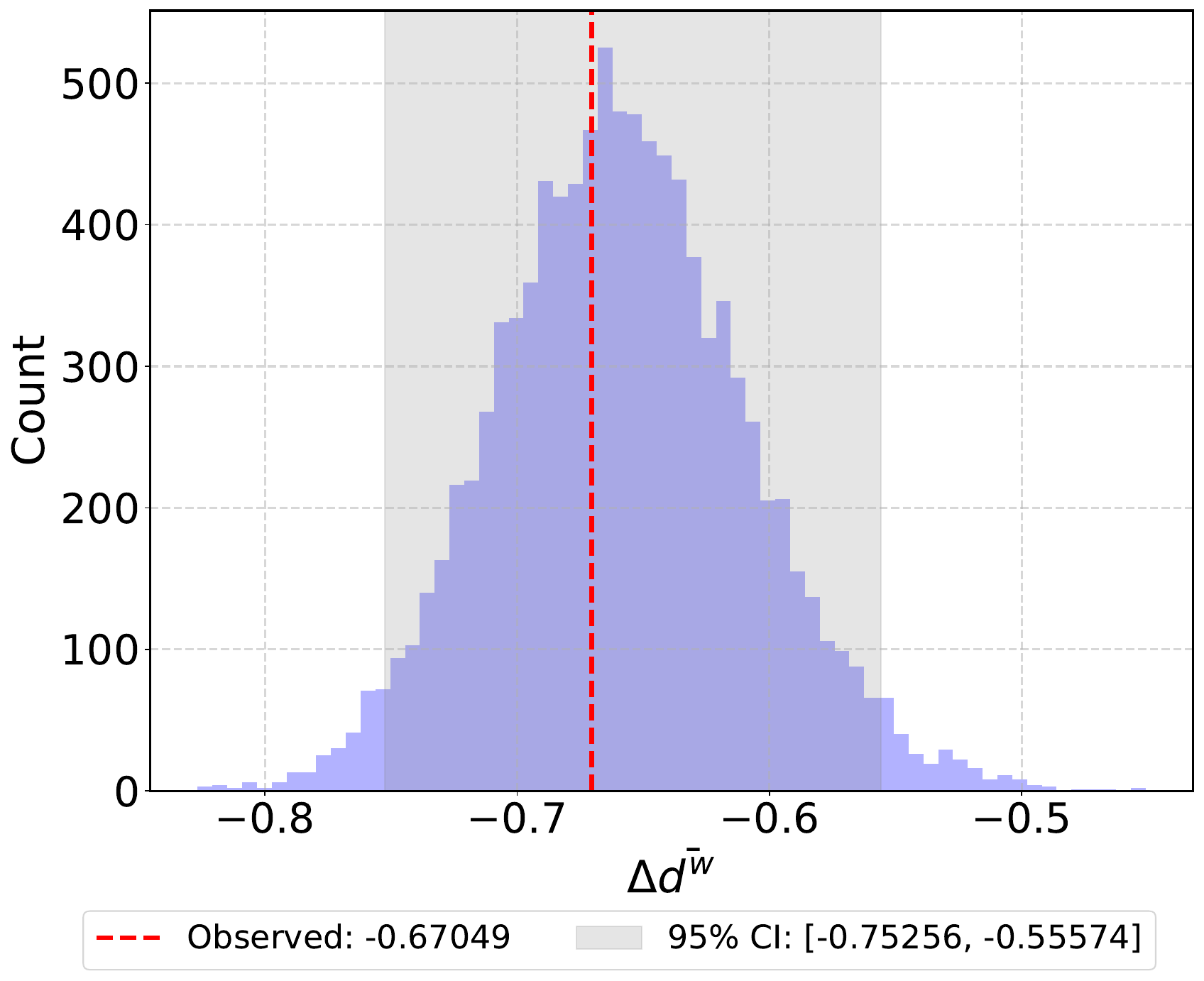}
        \end{subfigure}
        \caption{Reference distributions of the difference $\Delta I$ for the distance-based indices. The vertical line marks the observed $\Delta I_{int}$ and the shaded area represents the 95\% confidence interval.
        \label{fig:results_3}}
    \end{figure}

    Having established that SDumont publications act as structural bridges, we shall now analyze how this integrative role affects the reachability and efficiency of information flow within the network.
    \Cref{fig:results_3} shows the reference distributions for the distance-based indices.
    The observed differences for the diameter, weighted diameter, and mean distance~(\cref{fig:hist-diam,fig:hist-weighted-diam,fig:hist-avg-dist}) all fall below the 2.5\% quantiles of their respective reference distributions.
    This is particularly noticeable given that SDumont publications are responsible for keeping a significantly larger number of authors connected to the GCC~(\cref{fig:hist-gcc-size}).
    Despite this larger component, the paths between researchers become significantly shorter, confirming that these publications introduce shortcuts that compress the overall structure of the network.
    
    In contrast, the reduction in the mean weighted distance~(\cref{fig:hist-avg-weighted-dist}), while comparable in magnitude to its unweighted counterpart, falls within the 95\% confidence interval and is therefore not statistically significant.
    This is also noteworthy given the higher average frequency observed in SDumont publications~(\cref{fig:hist-avg-freq}).
    Despite this higher recurrence of collaboration, SDumont publications do not create significantly shorter frequency-weighted paths on average.
    This suggests that the frequent collaborations they involve are largely embedded within already well-established research groups, and consequently, they do not disproportionately compress the average weighted distance beyond what equivalent random publications would achieve.
    In essence, the significant reduction in the network's longest paths ($\Delta d_{max}$ and $\Delta d^w_{max}$) and in the average distance, contrasted with the unchanged average weighted distance, indicates that SDumont publications enhance reachability through infrequent weak ties, while the stability of weighted paths suggests the concentration of recurrent collaborations within local clusters, exemplifying the `strength of weak ties'~\cite{Granovetter1977,Fronczak2022}.
    
    Our analysis provides a clear affirmative answer to our research question:
    publications resulting from the use of SDumont do exhibit a distinct and statistically significant structuring effect on the co-authorship network of its users, compared to an equivalent set of external publications.
    Specifically, they play an integrative role, increasing cohesion of the GCC and reducing network fragmentation (number of connected components), while adding a comparatively small number of unique links.
    These publications also induce an increase in the average collaboration frequency.
    Nevertheless, the non-significant change in the average weighted distance is consistent with the interpretation that these recurrent interactions are likely concentrated within well-established research groups whose collaborative ties are not contingent upon the infrastructure.
    In addition, the main component shows significantly shorter average path lengths and a reduced diameter (weighted or not), unveiling a substantial gain in global reachability through weak ties.
    These ties are consistent with a role for SDumont in enabling broader or more cross-disciplinary collaboration (see~\cref{sec:conclusion}).
    Together, these results confirm that SDumont publications do shape the collaboration patterns of its user community, highlighting the sociotechnical influence of the supercomputer on the structure of scientific collaboration.


    \FloatBarrier

\subsection{Threats to Validity}\label{sec:threats}

    The findings presented so far should be interpreted in light of the observational nature of the study.
    The association between SDumont publications and changes in network structure does not, by itself, establish that SDumont \textit{caused} the underlying collaborations.
    Researchers may have previously established collaborative relationships for reasons unrelated to SDumont.
    The comparison with a reference distribution built from external publications from the same user cohort through cross-classified stratification reduces three important sources of heterogeneity, but does not eliminate all potential confounding factors.
    Consequently, the observed differences should be interpreted as evidence of a distinct structuring role associated with SDumont publications rather than as a causal estimate of the effect of SDumont on collaboration.
    
\section{Conclusion}\label{sec:conclusion}

    In this paper we investigated whether SDumont publications exhibit a distinct structuring effect on the scientific collaboration of its users.
    Rather than evaluating the impact of SDumont solely through direct scientific outputs (e.g.\ number of papers per year, percentage of papers per research area), we approached SDumont as a sociotechnical component of the Brazilian research ecosystem and examined whether its associated publications contribute differently to the structure of scientific collaboration.
    In this sense, this paper also contributes to a sociotechnical perspective on research infrastructures by showing how computational affordances may be associated with changes in the social structure through which scientific knowledge is produced, enabling an additional dimension for assessing infrastructure value.
    
    Using a weighted co-authorship network built from publications published by SDumont users between 2016 and 2022, we compared the structural changes associated with the removal of SDumont publications with a reference distribution obtained by randomly removing equivalent samples of external publications through cross-classified stratification. 
    The results indicate that SDumont publications play a distinctive, integrative role in the network.
    Their removal produces larger changes in the size of the giant connected component, the number of connected components, collaboration-path lenghts, and the frequency of co-authorship relations than would be expected from the reference distribution.
    These results provide evidence that SDumont publications have a disproportionate role in the organization of the collaboration network.
    An important aspect of this effect concerns the infrequent, weak ties that connect otherwise distinct clusters of recurrent collaborations. 
    Such ties are particularly relevant from a sociotechnical perspective because they may represent pathways through which SDumont connnects research communities that otherwise do not interact, or do so less frequently.
    
    It is worth noticing that network topology alone does not establish that these connections are cross-disciplinary.
    As future work, we intend to investigate this interpretation by extending the network analysis with the incorporation of information in the network about the research areas and affiliations associated with authors and publications.
    We envision the use of multilayer networks~\cite{10.1093/comnet/cnu016} as an strategy to accomplish this future investigation.

\subsection*{Use of Generative Artificial Intelligence}

We used GPT-5.6 Luna (OpenAI) and DeepSeek-v4-Flash-0731 (DeepSeek) as auxiliary tools to support the refinement of the paper's wording and critically examine aspects of the research design presented in the introduction. 
We independently reviewed and evaluated all suggestions and are solely responsible for the content, methodology, analysis, interpretations, and conclusions presented in this paper.

\subsection*{Acknowledgements}
This study was financed in part by the Coordenação de Aperfeiçoamento de Pessoal de Nível Superior - Brasil (CAPES) - Finance Code 001, and by FAPERJ - Fundação Carlos Chagas Filho de Amparo à Pesquisa do Estado do Rio de Janeiro, Process SEI-260003/008754/2026.

\bibliographystyle{sbc}
\bibliography{sbc-template}

@article{Li2025,
	title = {Analysis of the research collaboration organizational characteristics and scientific impact of large-scale research facilities: a case study of Chinese large-scale research facilities},
	volume = {130},
	issn = {0138-9130, 1588-2861},
	doi = {10.1007/s11192-025-05314-1},
	shorttitle = {Analysis of the research collaboration organizational characteristics and scientific impact of large-scale research facilities},
	pages = {2639--2671},
	number = {5},
	journal = {Scientometrics},
    year = {2025},
	shortjournal = {Scientometrics},
	author = {Li, Xinzhe and Lu, Xiao},
	langid = {english},
}

@article{Shah2024,
  author       = {Dhruvil Shah and
                  Rebecca Belshe and
                  Gil Speyer and
                  Jason Yalim},
  title        = {Measuring the Impact of Centralized High-Performance Computing with
                  Research Collaboration Networks},
  journal      = {{SN} Comput. Sci.},
  volume       = {5},
  number       = {5},
  pages        = {600},
  year         = {2024},
  doi          = {10.1007/S42979-024-02890-6},
}

@article{Silva2019,
  author       = {Fabio S. V. Silva and
                  Peter A. Schulz and
                  Everard C. M. Noyons},
  title        = {Co-authorship networks and research impact in large research facilities:
                  benchmarking internal reports and bibliometric databases},
  journal      = {Scientometrics},
  volume       = {118},
  number       = {1},
  pages        = {93--108},
  year         = {2019},
  doi          = {10.1007/S11192-018-2967-4},
}

@inproceedings{Lee2017,
  author       = {Sangkeun Lee and
                  Sudharshan S. Vazhkudai and
                  Raghul Gunasekaran},
  title        = {Applying Graph Analytics to Understand Compute Core Usage and Publication
                  Trends in a Petascale Supercomputing Facility},
  booktitle    = {2017 {IEEE} 24th International Conference on High Performance Computing ({HiPC})},
  location     = {Jaipur, India},
  pages        = {294--305},
  publisher    = {{IEEE} Computer Society},
  year         = {2017},
  doi          = {10.1109/HIPC.2017.00041},
}

@article{Hobson2021,
    author = {Hobson, Elizabeth A. and Silk, Matthew J. and Fefferman, Nina H. and Larremore, Daniel B. and Rombach, Puck and Shai, Saray and Pinter-Wollman, Noa},
    title = {A guide to choosing and implementing reference models for social network analysis},
    journal = {Biological Reviews},
    volume = {96},
    number = {6},
    pages = {2716-2734},
    doi = {https://doi.org/10.1111/brv.12775},
    url = {https://onlinelibrary.wiley.com/doi/abs/10.1111/brv.12775},
    year = {2021}
}

@article{Gomide2021,
    author = {Gomide, Janaina and Kling, Hugo and Figueiredo, Daniel},
    title = {Consolidating identities in anonymous ego-centred collaboration networks},
    journal = {Journal of Complex Networks},
    volume = {9},
    number = {1},
    pages = {cnab013},
    year = {2021},
    month = {02},
    issn = {2051-1329},
    doi = {10.1093/comnet/cnab013},
    url = {https://doi.org/10.1093/comnet/cnab013},
    eprint = {https://academic.oup.com/comnet/article-pdf/9/1/cnab013/37360752/cnab013.pdf},
}

@InProceedings{Kim2026,
    author="Kim, Jinseok",
    editor="Cherifi, Hocine
    and Rocha, Luis M.
    and Cherifi, Chantal
    and Ertem, Melissa Zeynep",
    title="Effects of Vertex Merging and Splitting on Large Coauthorship Networks: A Counterfactual Analysis",
    booktitle="Complex Networks {\&} Their Applications XIV",
    year="2026",
    publisher="Springer Nature Switzerland",
    address="Cham",
    pages="64--75",
    isbn="978-3-032-16645-6"
}

@article{Kim2021,
	title = {{ORCID}-linked labeled data for evaluating author name disambiguation at scale},
	volume = {126},
	issn = {0138-9130, 1588-2861},
	url = {http://link.springer.com/10.1007/s11192-020-03826-6},
	doi = {10.1007/s11192-020-03826-6},
	language = {en},
	number = {3},
	urldate = {2026-09-07},
	journal = {Scientometrics},
	author = {Kim, Jinseok and Owen-Smith, Jason},
	month = mar,
	year = {2021},
	pages = {2057--2083},
}

@techreport{OECD2019,
  title     = {Reference framework for assessing the scientific and socio-economic impact of research infrastructures},
  author    = {{OECD}},
  year      = {2019},
  type      = {OECD Science, Technology and Industry Policy Papers},
  number    = {65},
  institution  = {OECD Publishing},
  address   = {Paris},
  doi       = {10.1787/3ffee43b-en},
  url       = {https://www.oecd.org/en/publications/reference-framework-for-assessing-the-scientific-and-socio-economic-impact-of-research-infrastructures_3ffee43b-en.html}
}

@article{Smaldino2025,
	title = {Information architectures: a framework for understanding socio-technical systems},
	volume = {2},
	issn = {2731-8753},
	shorttitle = {Information architectures},
	url = {https://www.nature.com/articles/s44260-025-00037-z},
	doi = {10.1038/s44260-025-00037-z},
	language = {en},
	number = {1},
	urldate = {2026-09-19},
	journal = {npj Complexity},
	author = {Smaldino, Paul E. and Russell, Adam and Zefferman, Matthew R. and Donath, Judith and Foster, Jacob G. and Guilbeault, Douglas and Hilbert, Martin and Hobson, Elizabeth A. and Lerman, Kristina and Miton, Helena and Moser, Cody and Lasser, Jana and Schmer-Galunder, Sonja and Shapiro, Jacob N. and Zhong, Qiankun and Patt, Dan},
	month = apr,
	year = {2025},
	pages = {13},
}

@article{Towns2014,
  author={Towns, John and Cockerill, Timothy and Dahan, Maytal and Foster, Ian and Gaither, Kelly and Grimshaw, Andrew and Hazlewood, Victor and Lathrop, Scott and Lifka, Dave and Peterson, Gregory D. and Roskies, Ralph and Scott, J. Ray and Wilkins-Diehr, Nancy},
  journal={Computing in Science {\&} Engineering}, 
  title={{XSEDE}: Accelerating Scientific Discovery}, 
  year={2014},
  volume={16},
  number={5},
  pages={62-74},
  doi={10.1109/MCSE.2014.80}}

@article{Bianchini2026,
	title = {Scientific discovery in the age of {AI} and supercomputing},
	issn = {2045-2322},
	url = {https://www.nature.com/articles/s41598-026-63438-7},
	doi = {10.1038/s41598-026-63438-7},
	language = {en},
	urldate = {2026-09-23},
	journal = {Scientific Reports},
	author = {Bianchini, Stefano and Geuna, Aldo and Shermatov, Fazliddin},
	month = jul,
	year = {2026},
}

@article{Haodong2025,
	title = {Knowledge {Innovation} {Effect} of {University} {Computing} {Power} in {China}: {Evidence} from the top500 {Supercomputers}},
	volume = {66},
	issn = {0361-0365, 1573-188X},
	shorttitle = {Knowledge {Innovation} {Effect} of {University} {Computing} {Power} in {China}},
	url = {https://link.springer.com/10.1007/s11162-024-09822-6},
	doi = {10.1007/s11162-024-09822-6},
	language = {en},
	number = {1},
	urldate = {2026-02-23},
	journal = {Research in Higher Education},
	author = {Haodong, Yang and Jialin, Liu and Gaofeng, Wang},
	month = feb,
	year = {2025},
	pages = {9},
}

@book{Fienberg2007,
	address = {New York, NY},
	title = {The {Analysis} of {Cross}-{Classified} {Categorical} {Data}},
	copyright = {http://www.springer.com/tdm},
	isbn = {9780387728247 9780387728254},
	url = {http://link.springer.com/10.1007/978-0-387-72825-4},
	doi = {10.1007/978-0-387-72825-4},
	language = {en},
	urldate = {2026-09-27},
	publisher = {Springer New York},
	author = {Fienberg, Stephen E.},
	year = {2007},
}

@book{Cochran1977,
	address = {New York},
	edition = {3d ed},
	series = {Wiley series in probability and mathematical statistics},
	title = {Sampling techniques},
	isbn = {9780471162407},
	language = {eng},
	publisher = {J. Wiley \& sons},
	author = {Cochran, William Gemmel},
	year = {1977},
}

@article{Andridge2010,
    author = {Andridge, Rebecca R. and Little, Roderick J. A.},
    title = {A Review of Hot Deck Imputation for Survey Non-response},
    journal = {International Statistical Review},
    volume = {78},
    number = {1},
    pages = {40-64},
    doi = {https://doi.org/10.1111/j.1751-5823.2010.00103.x},
    url = {https://onlinelibrary.wiley.com/doi/abs/10.1111/j.1751-5823.2010.00103.x},
    eprint = {https://onlinelibrary.wiley.com/doi/pdf/10.1111/j.1751-5823.2010.00103.x},
    year = {2010}
}

@article{NORTH2002439,
title = {A Note on the Calculation of Empirical P Values from Monte Carlo Procedures},
journal = {The American Journal of Human Genetics},
volume = {71},
number = {2},
pages = {439-441},
year = {2002},
issn = {0002-9297},
doi = {https://doi.org/10.1086/341527},
url = {https://www.sciencedirect.com/science/article/pii/S0002929707604911},
author = {B.V. North and D. Curtis and P.C. Sham}
}

@incollection{Granovetter1977,
	title = {The {Strength} of {Weak} {Ties}},
	isbn = {9780124424500},
	url = {https://linkinghub.elsevier.com/retrieve/pii/B9780124424500500250},
	doi = {10.1016/B978-0-12-442450-0.50025-0},
	language = {en},
	urldate = {2026-09-29},
	booktitle = {Social {Networks}},
	publisher = {Elsevier},
	author = {Granovetter, Mark S.},
	year = {1977},
	pages = {347--367},
}

@article{Fronczak2022,
	title = {Scientific success from the perspective of the strength of weak ties},
	volume = {12},
	issn = {2045-2322},
	url = {https://www.nature.com/articles/s41598-022-09118-8},
	doi = {10.1038/s41598-022-09118-8},
	language = {en},
	number = {1},
	urldate = {2026-09-30},
	journal = {Scientific Reports},
	author = {Fronczak, Agata and Mrowinski, Maciej J. and Fronczak, Piotr},
	month = mar,
	year = {2022},
	pages = {5074},
}

@article{Knepper2016,
	title = {Comparing the {Consumption} of {CPU} {Hours} with {Scientific} {Output} for the {Extreme} {Science} and {Engineering} {Discovery} {Environment} ({XSEDE})},
	volume = {11},
	issn = {1932-6203},
	doi = {10.1371/journal.pone.0157628},
	language = {en},
	number = {6},
	journal = {PLOS ONE},
	author = {Knepper, Richard and Börner, Katy},
	editor = {Castiglione, Filippo},
	month = jun,
	year = {2016},
}

@article{Stewart2023,
	title = {Use of accounting concepts to study research: return on investment in {XSEDE}, a {US} cyberinfrastructure service},
	volume = {128},
	issn = {0138-9130, 1588-2861},
	doi = {10.1007/s11192-022-04539-8},
	language = {en},
	number = {6},
	urldate = {2026-02-23},
	journal = {Scientometrics},
	author = {Stewart, Craig A. and Costa, Claudia M. and Wernert, Julie A. and Snapp-Childs, Winona and Bland, Marques and Blood, Philip and Campbell, Terry and Couvares, Peter and Fischer, Jeremy and Hancock, David Y. and Hart, David L. and Jankowski, Harmony and Knepper, Richard and McMullen, Donald F. and Mehringer, Susan and Pierce, Marlon and Rogers, Gary and Sinkovits, Robert S. and Towns, John},
	month = jun,
	year = {2023},
	pages = {3225--3255},
}

@inproceedings{Wang2018,
  author       = {Fugang Wang and
                  Gregor von Laszewski and
                  Timothy Whitson and
                  Geoffrey C. Fox and
                  Thomas R. Furlani and
                  Robert L. DeLeon and
                  Steven M. Gallo},
  editor       = {Sergiu Sanielevici},
  title        = {Evaluating the Scientific Impact of {XSEDE}},
  booktitle    = {Proceedings of the Practice and Experience on Advanced Research Computing,
                  {PEARC} 2018, Pittsburgh, PA, USA, July 22-26, 2018},
  pages        = {10:1--10:8},
  publisher    = {{ACM}},
  year         = {2018},
  doi          = {10.1145/3219104.3219124},
  bibsource    = {dblp computer science bibliography, https://dblp.org}
}

@inproceedings{Laszewski2021,
  author       = {Gregor von Laszewski and
                  Fugang Wang and
                  Geoffrey C. Fox},
  editor       = {Joseph Paris and
                  Jackie Milhans and
                  Betsy Hillery and
                  Sharon Broude Geva and
                  Patrick Schmitz and
                  Robert S. Sinkovits},
  title        = {Comprehensive Evaluation of XSEDE's Scientific Impact using Semantic
                  Scholar Data},
  booktitle    = {{PEARC} '21: Practice and Experience in Advanced Research Computing,
                  Boston, MA, USA, July 18-22, 2021},
  pages        = {50:1--50:4},
  publisher    = {{ACM}},
  year         = {2021},
  doi          = {10.1145/3437359.3465601},
  bibsource    = {dblp computer science bibliography, https://dblp.org}
}

@article{Rodrigues2026,
	title = {Prediction and inference in complex networks: {A} brief review and perspectives},
	volume = {153},
	issn = {0295-5075, 1286-4854},
	shorttitle = {Prediction and inference in complex networks},
	url = {https://iopscience.iop.org/article/10.1209/0295-5075/ae2950},
	doi = {10.1209/0295-5075/ae2950},
	number = {2},
	urldate = {2026-09-30},
	journal = {Europhysics Letters},
	author = {Rodrigues, Francisco A.},
	month = jan,
	year = {2026},
	pages = {21002},
}

@inproceedings{Stewart2019,
    author = {Stewart, Craig A. and Apon, Amy and Hancock, David Y. and Furlani, Thomas and Sill, Alan and Wernert, Julie and Lifka, David and Berente, Nicholas and Cheatham, Thomas and Slavin, Shawn D.},
    title = {Assessment of non-financial returns on cyberinfrastructure: A survey of current methods},
    year = {2019},
    isbn = {9781450372794},
    publisher = {Association for Computing Machinery},
    address = {New York, NY, USA},
    doi = {10.1145/3355738.3355749},
    booktitle = {Proceedings of the Humans in the Loop: Enabling and Facilitating Research on Cloud Computing},
    articleno = {2},
    numpages = {10},
    location = {Chicago, IL, USA},
    series = {HARC '19}
}

@article{10.1093/comnet/cnu016,
    author = {Kivelä, Mikko and Arenas, Alex and Barthelemy, Marc and Gleeson, James P. and Moreno, Yamir and Porter, Mason A.},
    title = {Multilayer networks},
    journal = {Journal of Complex Networks},
    volume = {2},
    number = {3},
    pages = {203-271},
    year = {2014},
    month = {09},
    issn = {2051-1310},
    doi = {10.1093/comnet/cnu016},
    url = {https://doi.org/10.1093/comnet/cnu016},
    eprint = {https://academic.oup.com/comnet/article-pdf/2/3/203/9130906/cnu016.pdf},
}

\end{document}